\documentclass[%
 reprint,
 superscriptaddress,
 amsmath,amssymb,
 aps,
 prl,
]{revtex4-2}

\usepackage{graphicx}% Include figure files
\usepackage{dcolumn}% Align table columns on decimal point
\usepackage{bm}% bold math
\usepackage{siunitx}

\begin{document}

\title{Bogoliubov-Mode Spectroscopy and Indirect Motional Thermometry via Floquet-Induced Sideband Transitions in a Trapped Ion}% Force line breaks with \\

\author{Tetsu Kinase}
\email{tetsukinase@gmail.com}
\affiliation{
Komaba Institute for Science (KIS), The University of Tokyo, Meguro-ku, Tokyo, 153-8902, Japan
}

\author{Ippei Nakamura}
\affiliation{
Komaba Institute for Science (KIS), The University of Tokyo, Meguro-ku, Tokyo, 153-8902, Japan
}

\author{Atsushi Noguchi}%
\email{u-atsushi@g.ecc.u-tokyo.ac.jp}
\affiliation{
Komaba Institute for Science (KIS), The University of Tokyo, Meguro-ku, Tokyo, 153-8902, Japan
}
\affiliation{
RIKEN Center for Quantum Computing (RQC), Wako, Saitama 351–0198, Japan
}
\affiliation{Inamori Research Institute for Science (InaRIS), Kyoto-shi, Kyoto 600-8411, Japan}

\date{\today}% It is always \today, today,

\begin{abstract}
We demonstrate the generation of Bogoliubov modes in the motion of a single trapped ion. By applying a detuned single-mode squeezing drive, we resolve signal and idler motional sidebands and observe that the idler transitions obey selection rules opposite to those of the signal transitions. We further demonstrate phase-dependent quantum interference between signal and idler sideband transitions. Extending this approach to two-mode squeezing, we perform indirect motional thermometry by extracting the phonon occupation of one mode from the idler sideband asymmetry of another. Our results establish trapped-ion motion as a platform for probing and controlling Bogoliubov excitations, with potential applications in synthetic-dimensional quantum simulation and thermometry of modes inaccessible to direct spectroscopy.
\end{abstract}

\maketitle

%\tableofcontents

Parametric pump provides a powerful means of engineering the excitation structure of quantum harmonic oscillators \cite{agarwal1994strong, shafiee2020nonlinear, zhong2013squeezing, vezio2020quantum, fani2021level, yamaji2022spectroscopic}. Under detuned parametric pump, the resulting excitation modes can be described by Bogoliubov operators that mix the original bosonic creation and annihilation operators \cite{qin2018exponentially, leroux2018enhancing}. In the laboratory frame, the excitation structure of these modes can be understood within the framework of Floquet theory, which describes the quasienergy structure of periodically driven quantum systems \cite{shirley1965solution,eckardt2017colloquium}. Spectroscopic investigation and coherent control of transitions involving Bogoliubov excitations provide a means of exploring their quantum properties and exploiting them for quantum-state engineering.

In trapped-ion systems, sideband transitions coupling internal states to motional states enable motional-state control and spectroscopy at the single-phonon level \cite{king1998cooling,meekhof1996generation}. These capabilities have enabled a wide range of quantum control techniques, including ground-state cooling \cite{king1998cooling,schulz2008sideband}, the preparation of nonclassical motional states \cite{meekhof1996generation,um2016phonon,matsos2024robust}, and motional squeezing \cite{burd2019quantum, burd2021quantum, buazuavan2026squeezing}. Extending these techniques to parametrically driven motional systems provides an opportunity to investigate the spectroscopic properties of Bogoliubov modes, which remain largely unexplored experimentally in trapped-ion systems. %These capabilities allow us to examine how Bogoliubov mixing manifests itself in motional sideband spectra and to probe the coherence between the resulting transition pathways.

\begin{figure}[b]
\includegraphics[keepaspectratio, width=0.45\textwidth]{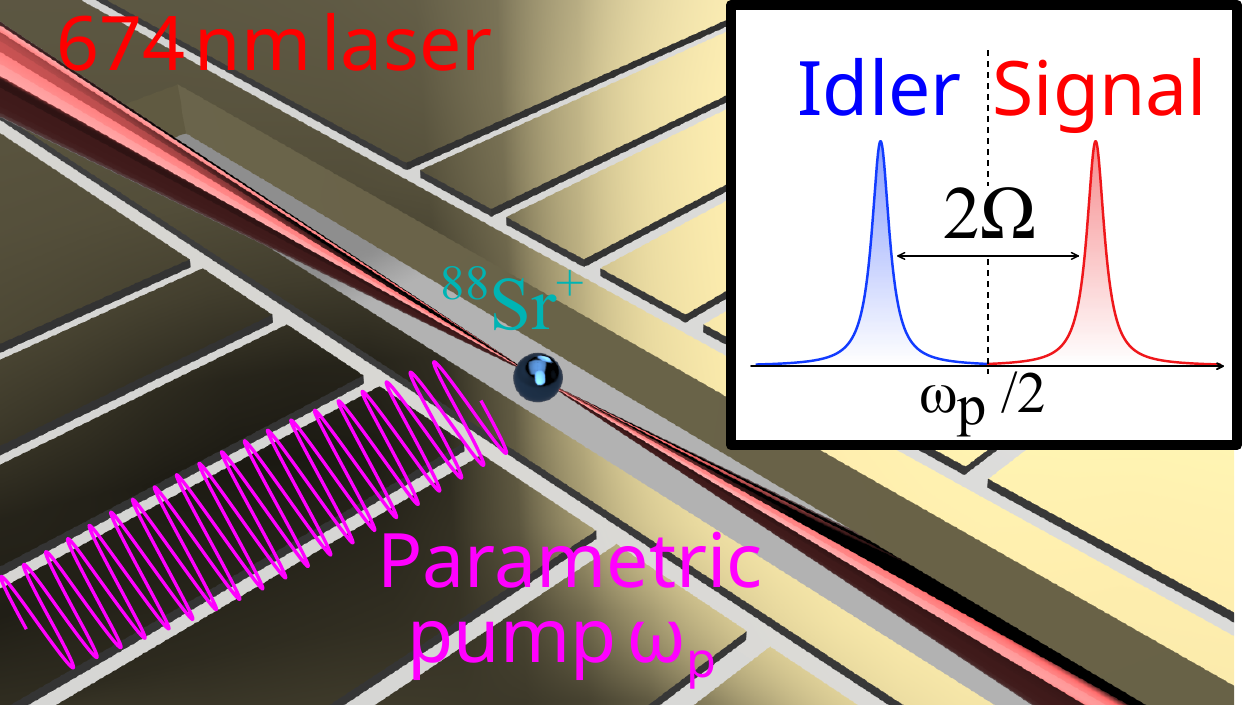}% Here is how to import EPS art
\caption{\label{figure1} Schematic of the experimental setup for generating and probing Bogoliubov modes in a single trapped ion. A parametric modulation of the trapping potential produces signal and idler sidebands, which are probed by a \SI{674}{nm} laser. Inset: Frequency splitting of the signal and idler modes under parametric pumping. The two modes are separated in frequency by $2\Omega$, where $\Omega$ is the Bogoliubov eigenfrequency.}
\end{figure}

In this Letter, we demonstrate quantum spectroscopy and coherent control of Bogoliubov modes generated by parametrically pumping the phonon state of a single trapped ion. Whereas previous studies of single-mode squeezing (SMS) in trapped ions have primarily focused on the generation of nonclassical motional states \cite{meekhof1996generation,burd2019quantum,burd2021quantum,buazuavan2026squeezing}, we investigate the quasienergy structure of Bogoliubov excitations formed under parametric pumping and their transition properties. In particular, we experimentally demonstrate that the mixing of creation and annihilation operators associated with the Bogoliubov transformation leads to a reversal of the transition selection rules for the idler sidebands relative to those for the signal sidebands. By sequentially driving the signal blue sideband and the idler red sideband, we observe interference fringes controlled by the parametric pump phase. We also demonstrate indirect motional thermometry using a two-mode squeezing (TMS) interaction \cite{metzner2024two,millican2025engineering}. This interaction maps information about the motional state of one mode onto the idler sideband response of the other mode. This enables us to estimate the motional temperature without directly probing the target mode. These results provide spectroscopic evidence of the excitation structure and phase coherence of Bogoliubov modes. Since our approach does not require a specialized trap design, it can be readily implemented in conventional trapped-ion systems, opening opportunities for quantum simulation in synthetic Floquet lattices.

\begin{figure*}[t]
\includegraphics[keepaspectratio, width=0.8\textwidth]{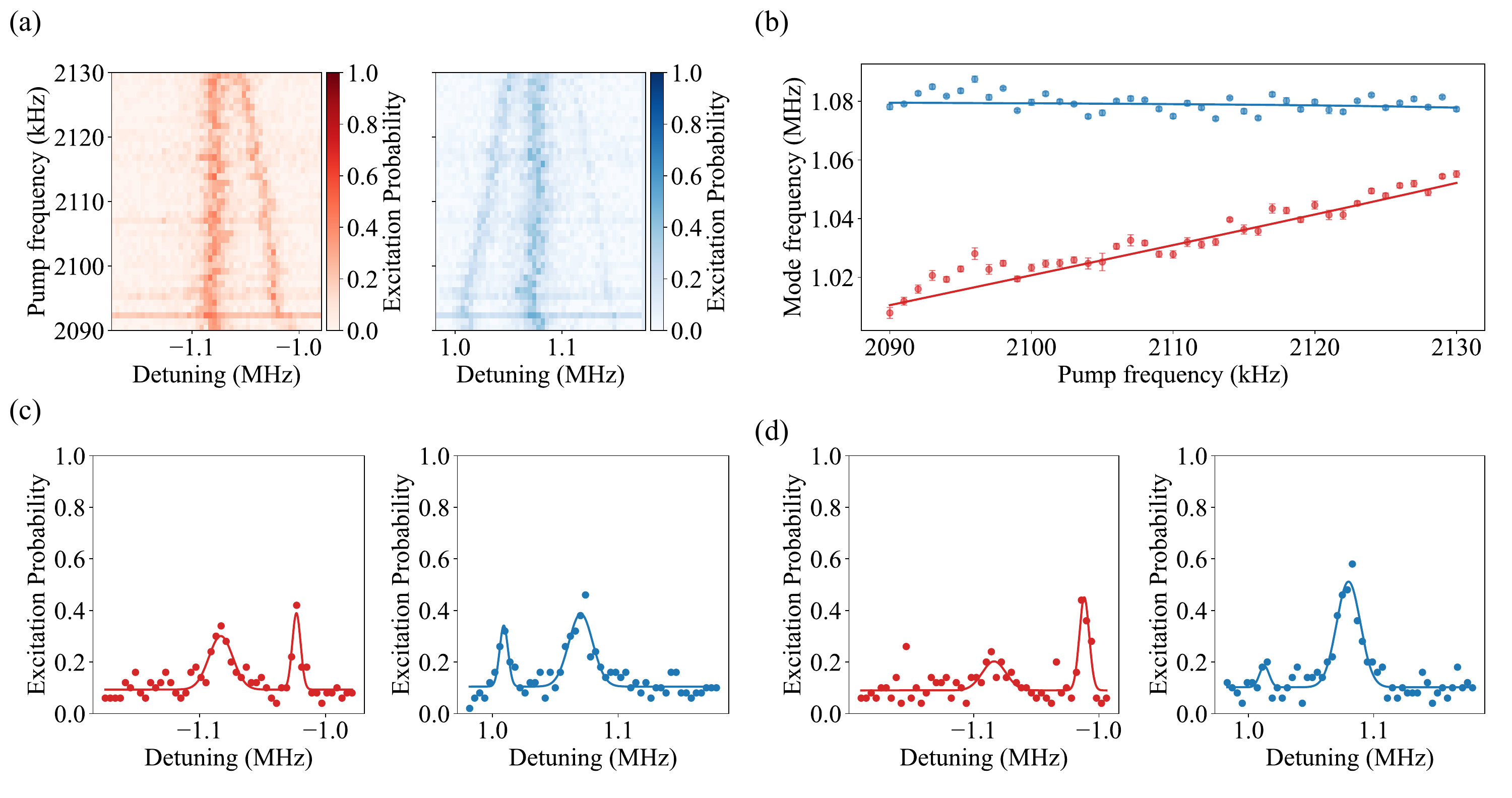}% Here is how to import EPS art
\caption{\label{figure2}Spectroscopy of Bogoliubov modes under parametric pumping. (a) Two-dimensional excitation spectra obtained after Doppler cooling. The horizontal and vertical axes represent the laser frequency and parametric pump frequency, respectively. The left and right panels correspond to the RSB and BSB transitions, respectively. (b) Resonance frequencies extracted from the spectra in (a) as a function of the parametric pump frequency. The points represent the experimentally determined resonance frequencies, while the solid curves show fits to the data. (c) Excitation spectra obtained after Doppler cooling at $\omega_{\mathrm{p}}=2\pi\times\SI{2095}{kHz}$. The left and right panels correspond to the RSB and BSB transitions, respectively. The points represent the experimental data, and the solid curves are fits to the data. (d) Excitation spectra obtained after sideband cooling.}
\end{figure*}

The experimental setup is illustrated in Fig.~\ref{figure1}. A single $^{88}\mathrm{Sr}^{+}$ is confined in a monolithic linear ion trap \cite{kinase2026mode}. By applying a parametric pump at frequency $\omega_{\mathrm{p}}$ to the DC electrode, we periodically modulate the ion's trapping potential. We define the qubit ground and excited states as $|{S}_{1/2},m=-1/2\rangle=|g\rangle$ and $|{D}_{5/2},m=-5/2\rangle=|e\rangle$, respectively, and coherently manipulate these states using the $\SI{674}{nm}$ laser \cite{akerman2015universal}. The radial secular frequencies $\omega_{x}$ and $\omega_{y}$ and the axial secular frequency $\omega_{z}$ are $(\omega_{x},\omega_{y},\omega_{z})\cong2\pi\times(1.08, 1.31, 0.35)\ \si{MHz}$. We denote the radial motional modes along the $x$ and $y$ axes as modes $a$ and $b$, respectively, with the corresponding annihilation and creation operators $\hat{a},\hat{a}^{\dagger}$ and $\hat{b},\hat{b}^{\dagger}$.

The Hamiltonian describing the ion's motion under a single-mode squeezing (SMS) interaction is given by
\begin{equation}
\label{equation1}
\hat{H}(t)=\hbar\omega_{x}\hat{a}^{\dagger}\hat{a}+\hbar\lambda
\cos(\omega_{\mathrm{p}}t-\phi_{\mathrm{p}})(\hat{a}+\hat{a}^\dagger)^2
\end{equation}
where $\phi_{\mathrm{p}}$ and $\lambda$ denote the phase and coupling strength of the parametric pump, respectively. To describe the motional dynamics under the SMS interaction, we transform Eq.~(\ref{equation1}) into a frame rotating at frequency $\omega_{\mathrm{p}}/2$ and apply the rotating-wave approximation, yielding
\begin{equation}
    \hat{H}_{\mathrm{eff}}
    =\hbar\delta \hat{a}^\dagger \hat{a}
    +\frac{\hbar\lambda}{2}
    (\hat{a}^2+\hat{a}^{\dagger 2})
\end{equation}
where $\delta=\omega_{x}-\omega_{\mathrm{p}}/2$ is the detuning of the parametric pump. Here, we set the pump phase to zero for simplicity. This Hamiltonian can be diagonalized by the Bogoliubov transformation \(\hat{a}=u \hat{c}+v \hat{c}^\dagger\), where \(\hat{c}\) and \(\hat{c}^\dagger\) are the annihilation and creation operators of the Bogoliubov mode, respectively, with coefficients \(u=\cosh r\) and \(v=\sinh r\). The squeezing parameter \(r\) is defined by \(\tanh(2r)=-\lambda/\delta\), and the magnitude of the Bogoliubov eigenfrequency in the regime \(|\delta|>|\lambda|\) is given by \(\Omega=\sqrt{\delta^2-\lambda^2}\). Expressing the laboratory-frame annihilation and creation operators in terms of the Bogoliubov operators yields
\begin{eqnarray}
\label{equation3}
    \hat{a}&=u \hat{c}e^{-i(\omega_{\mathrm{p}}/2+\Omega)t}+v \hat{c}^\dagger e^{-i(\omega_{\mathrm{p}}/2-\Omega)t},\nonumber \\
    \hat{a}^{\dagger}&=u \hat{c}^{\dagger}e^{i(\omega_{\mathrm{p}}/2+\Omega)t}+v\hat{c}e^{i(\omega_{\mathrm{p}}/2-\Omega)t}.
\end{eqnarray}
These expressions reveal two frequency components arising from a single motional mode under parametric pumping, referred to as the signal and idler. Their frequencies are $\omega_{\mathrm{s}}=\omega_{\mathrm{p}}/2+\Omega$ and $\omega_{\mathrm{i}}=\omega_{\mathrm{p}}/2-\Omega$, respectively, with a frequency splitting of $2\Omega$ shown in the inset of Fig.~\ref{figure1}. 

To describe the dynamics of the full system, we must consider the Floquet quasienergy structure, including the motional states obtained through the Bogoliubov transformation and the internal electronic states of the ion. The motional states obtained through the Bogoliubov transformation are characterized by the Bogoliubov phonon number $N$, which is the eigenvalue of the number operator $\hat{c}^{\dagger}\hat{c}$ and satisfies $\hat{c}^{\dagger}\hat{c}|N\rangle=N|N\rangle$. In contrast, the laboratory-frame Hamiltonian in Eq.~\ref{equation1} is periodic in time with period $T_{\mathrm{p}}$, and its energy structure is therefore described by Floquet quasienergies. In Floquet theory, quasienergies differing by integer multiples of $\hbar\omega_{\mathrm{p}}$ correspond to the same physical state\cite{shirley1965solution,eckardt2015high}. By including the energy of the internal electronic states of the ion, we obtain the Floquet quasienergy $\mathcal E(s,N;m)$ as
\begin{equation}
\mathcal E(s,N;m)=E_s+\hbar N\left(\frac{\omega_{\mathrm{p}}}{2}+\Omega\right)+m\hbar\omega_{\mathrm{p}}+C.
\end{equation}
where \(s\in\{g,e\}\) denotes the internal electronic state of the ion, \(E_s\) is its energy, and the integer \(m\) is the Floquet index specifying quasienergy shifts in integer multiples of \(\hbar\omega_{\mathrm{p}}\) \cite{supplemental}. The term \(C\) is a state-independent energy offset. Hereafter, we denote the energy eigenstates labeled by these quantum numbers as \(|s,N;m\rangle\).

To investigate the spectroscopic response of these Bogoliubov modes, we simultaneously applied the parametric pump and a sideband probe after Doppler cooling. Figure~\ref{figure2}(a) shows the two-dimensional excitation spectrum obtained by scanning the parametric pump frequency $\omega_{\mathrm{p}}$ and the laser probe frequency. As the pump frequency was varied, characteristic changes were observed in both the red-sideband (RSB) and blue-sideband (BSB) spectra. The resonance frequencies extracted from these measurements are plotted in Fig.~\ref{figure2}(b), where the blue and red points correspond to the signal and idler RSB resonances, respectively. The solid curves represent fits to $\omega_{\mathrm{s,i}}=\omega_{\mathrm{p}}/2\pm\Omega$, yielding a coupling strength of $\lambda=2\pi\times9.0 \pm \SI{0.8}{kHz}$. Figures~\ref{figure2}(c) and \ref{figure2}(d) show the sideband spectra obtained after Doppler cooling and sideband cooling to near the motional ground state, respectively, at $\omega_{\mathrm{p}}=2\pi\times\SI{2095}{kHz}$. The excitation probability ratios were determined from the peak heights of the fitted spectra, with a common linewidth imposed on the RSB and BSB peaks for each of the signal and idler transitions. As shown in Fig.~\ref{figure2}(c), the excitation probability ratios of the signal RSB to BSB and the idler BSB to RSB after Doppler cooling were $0.74\pm0.09$ and $0.80\pm0.14$, respectively. In contrast, after sideband cooling, these ratios decreased to $0.275\pm0.060$ and $0.23\pm0.10$, respectively, confirming the suppression of the signal RSB and idler BSB transitions. The uncertainties in these ratios were estimated from the fitting uncertainties. As follows from Eq.~(\ref{equation3}), the signal BSB and RSB transitions correspond to the creation and annihilation of a Bogoliubov phonon, respectively, as in a conventional oscillator. In contrast, these selection rules are reversed for the idler, where the RSB and BSB transitions correspond to Bogoliubov phonon creation and annihilation, respectively. Consequently, reducing the initial phonon occupation suppresses the signal RSB and idler BSB transitions, whereas the signal BSB and idler RSB transitions remain observable, as shown in Fig.~\ref{figure2}(d).

These transitions can be described in terms of states labeled by the Bogoliubov phonon number $N$ and Floquet index $m$. Specifically, the signal BSB and RSB transitions correspond to \(|g,N;m\rangle\rightarrow |e,N+1;m\rangle\) and \(|g,N;m\rangle\rightarrow |e,N-1;m\rangle\), respectively. In contrast, the idler RSB and BSB transitions involve energy exchange with the Floquet index and the Bogoliubov phonon, which are described by \(|g,N;m\rangle\rightarrow |e,N+1;m-1\rangle\) and \(|g,N;m\rangle\rightarrow |e,N-1;m+1\rangle\), respectively \cite{supplemental}. In particular, for $N=0$, the signal RSB and idler BSB transitions are forbidden because they require the annihilation of a Bogoliubov phonon. Experimentally, we observe strong suppression of these transitions upon reducing the initial phonon occupation through sideband cooling.

\begin{figure}[t]
\includegraphics[keepaspectratio, width=0.4\textwidth]{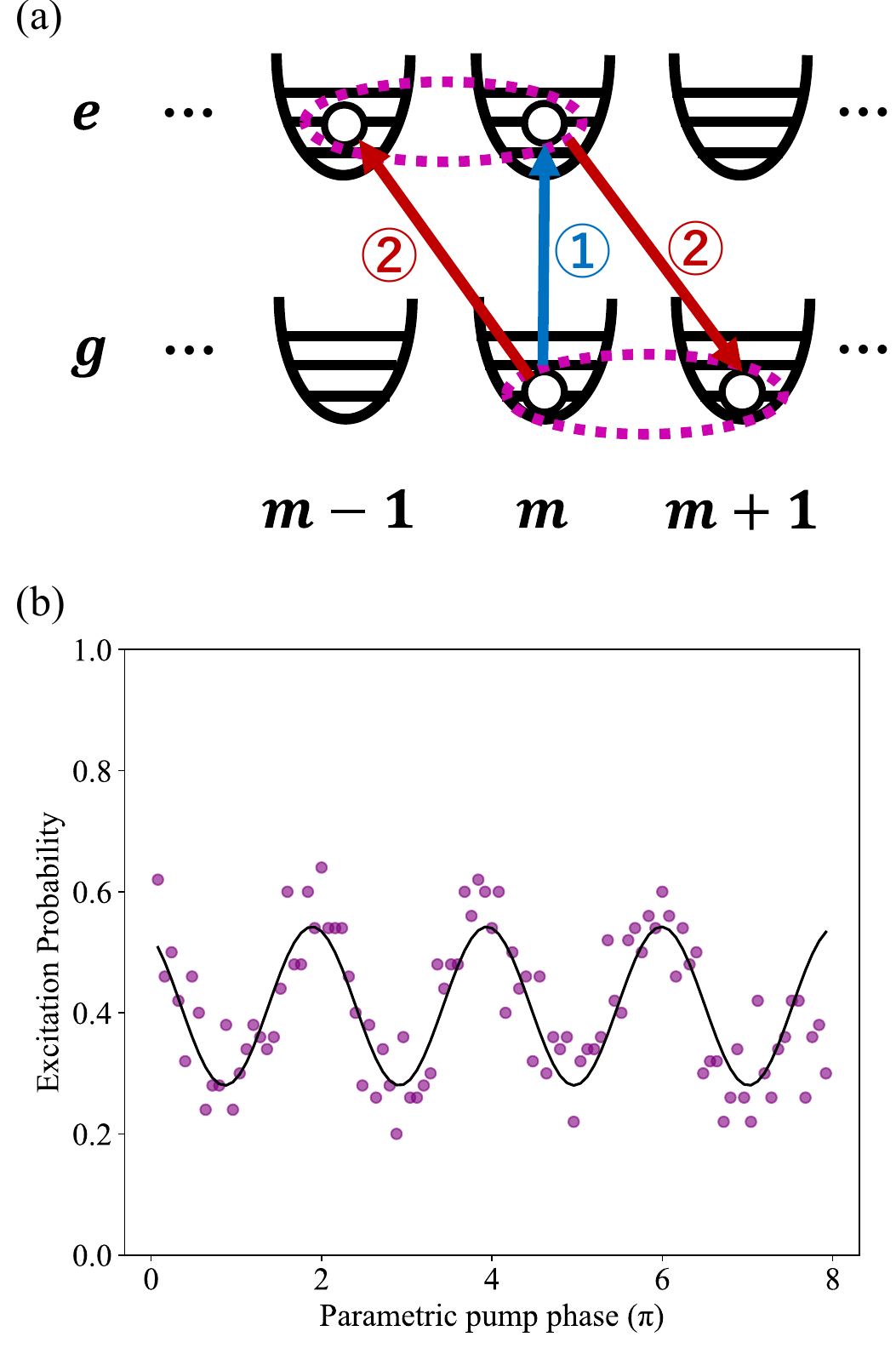}% Here is how to import EPS art
\caption{\label{figure3} Observation of the Peierls phase in a Floquet lattice. (a) Schematic of the transition pathways in the Floquet lattice. The equally spaced energy levels in the harmonic potential represent the vibrational energy levels of the Bogoliubov phonons. (b) Excitation probability as a function of the parametric pump phase. The purple points represent the experimental data, and the black solid curve is a sinusoidal fit to the data.}
\end{figure}

To investigate the phase coherence between the signal and idler transitions, we performed an interference experiment combining the signal BSB and idler RSB transitions. Figure~\ref{figure3}(a) illustrates the transition pathways in a one-dimensional Floquet lattice defined by the internal electronic states, motional states, and Floquet indices. First, we applied a pulse of fixed duration on the signal BSB transition to prepare a superposition of the initial state \(|g,0;m\rangle\) and the excited state \(|e,1;m\rangle\) [Fig.~\ref{figure3}(a), \textcircled{\scriptsize 1}]. We then applied a pulse of fixed duration on the idler RSB transition to coherently couple states with different Floquet indices [Fig.~\ref{figure3}(a), \textcircled{\scriptsize 2}]. Following this sequence, the final state can be expressed as a superposition of four states:
\begin{eqnarray}
    |\psi\rangle = &c_{0}|g,0;m\rangle + c_{1}e^{-i(\phi_{\mathrm{s}}-\phi_{\mathrm{i}}+\phi_{\mathrm{p}})}|g,0;m+1\rangle\nonumber\\ 
    + &c_{2}e^{-i\phi_{\mathrm{s}}}|e,1;m\rangle + c_{3}e^{-i(\phi_{\mathrm{i}}-\phi_{\mathrm{p}})}|e,1;m-1\rangle
\end{eqnarray}
\noindent
where $\phi_{\mathrm{s}}$ and $\phi_{\mathrm{i}}$ are the laser phases of the signal BSB and idler RSB transitions, respectively, $\phi_{\mathrm{p}}$ is the parametric pump phase, and $c_{0}\sim c_{3}$ are the probability amplitudes of the corresponding states. Importantly, states differing only in their Floquet indices represent the same physical state in a periodically driven system. Thus, the pairs \(|g,0;m\rangle\) and \(|g,0;m+1\rangle\), and \(|e,1;m\rangle\) and \(|e,1;m-1\rangle\), correspond to the same physical states, allowing the transition amplitudes associated with the respective pathways to interfere. The relative phase governing this interference is determined by the coupling phases of the signal BSB and idler RSB transitions. In particular, the coupling phase of the idler RSB transition depends on the parametric pump phase, allowing the interference condition to be  controlled by varying $\phi_{\mathrm{p}}$.

Figure~\ref{figure3}(b) shows the measured excitation probability of the internal electronic state as a function of the parametric pump phase. We observe clear periodic oscillations in the excitation probability, demonstrating the phase coherence between the interfering Floquet transition pathways. These oscillations further establish that the phases associated with the couplings between Floquet states can be controlled through the parametric pump. In a one-dimensional lattice, such coupling phases can be interpreted as Peierls phases \cite{peierls1933theorie,gorg2019realization}. Our experiment thus demonstrates phase-dependent quantum interference between Floquet transition pathways, providing an experimental signature of Peierls-phase-controlled interference in a one-dimensional Floquet lattice. To our knowledge, this is the first demonstration of quantum interference between distinct Floquet-induced sideband transitions in a trapped-ion system. This establishes a route toward quantum simulation using Floquet-engineered motional states of trapped ions.
\begin{figure}[b]
\includegraphics[keepaspectratio, width=0.45\textwidth]{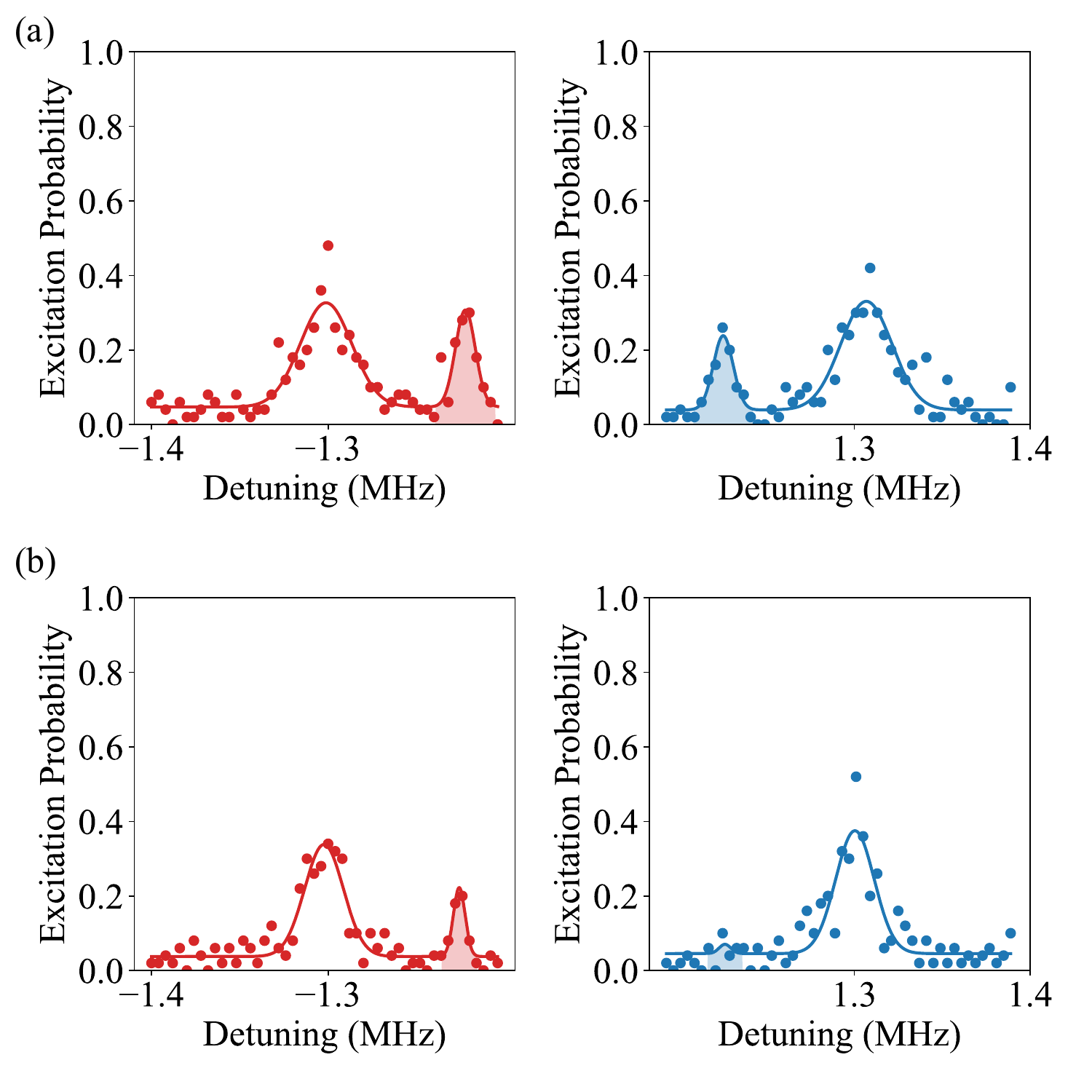}% Here is how to import EPS art
\caption{\label{figure4} Indirect motional thermometry. (a) Sideband spectra obtained after Doppler cooling under the TMS interaction. The left and right panels correspond to the RSB and BSB transitions, respectively. The points represent the experimental data, and the solid curves are Gaussian fits. The shaded regions correspond to the idler sideband peaks. (b) Sideband spectra of the mode $b$ obtained after sideband cooling of the mode $a$. Cooling the mode $a$ selectively suppresses the idler BSB transition of the mode $b$.}
\end{figure}

Next, we implemented a detuned two-mode squeezing (TMS) interaction by modulating the trapping potential near the sum frequency of two orthogonal motional modes. The Hamiltonian describing the TMS interaction in the rotating frame is given by
\begin{eqnarray}
\hat{H}_{\mathrm{rot}}&=\hbar\frac{\delta_{\mathrm{TM}}}{2}(\hat{a}^\dagger \hat{a}+\hat{b}^\dagger \hat{b})+\hbar\frac{\Delta_{xy}}{2}(\hat{a}^\dagger \hat{a}-\hat{b}^\dagger \hat{b})\nonumber \\
&+\hbar\frac{\lambda_{\mathrm{TM}}}{2}\left(e^{i\phi_{\mathrm{p}}}\hat{a}^\dagger \hat{b}^\dagger+e^{-i\phi_{\mathrm{p}}}\hat{a}\hat{b}
\right)
\end{eqnarray}
where $\delta_{\mathrm{TM}}=\omega_x+\omega_y-\omega_{\mathrm{p}}$ and $\Delta_{xy}=\omega_x-\omega_y$. This Hamiltonian can be diagonalized by the Bogoliubov transformation $\hat{a}=u_{\mathrm{TM}}\hat{d}_{1}+v_{\mathrm{TM}}\hat{d}_{2}^\dagger,\hat{b}=u_{\mathrm{TM}}\hat{d}_{2}+v_{\mathrm{TM}}\hat{d}_{1}^\dagger$, where $\hat{d}_{1},\hat{d}_{2}$ and $\hat{d}^{\dagger}_{1},\hat{d}^{\dagger}_{2}$ are the annihilation and creation operators of the Bogoliubov modes, respectively. The transformation coefficients are $u_{\mathrm{TM}}=\cosh{r_{\mathrm{TM}}},\ v_{\mathrm{TM}}=e^{i\phi_{\mathrm{p}}}\sinh{r_{\mathrm{TM}}}$, with the squeezing parameter defined by \(\tanh(2r_{\mathrm{TM}})=-\lambda_{\mathrm{TM}}/\delta_{\mathrm{TM}}\). As in the SMS case, signal and idler sidebands emerge in the spectra of both motional modes. Focusing on the mode $b$, the idler sideband intensity ratio $R_{\mathrm{idler},b}$ in the limit $r_{\mathrm{TM}}\ll1$ is given by
\begin{eqnarray}
    R_{\mathrm{idler},b}&=\frac{n_a\cosh^2(r_{\mathrm{TM}})+(n_b+1)\sinh^2(r_{\mathrm{TM}})}{n_a\cosh^2(r_{\mathrm{TM}})+(n_b+1)\sinh^2(r_{\mathrm{TM}})+1}\nonumber\\
    &\cong \frac{n_a}{n_a+1}
\end{eqnarray}
where $n_a$ and $n_b$ denote the mean phonon occupations of modes $a$ and $b$, respectively. This relation shows that, in the regime $r_{\mathrm{TM}}\ll1$, the motional temperature of one mode can be inferred from the idler sideband spectrum of the other.

Figure~\ref{figure4} shows the measured sideband spectra of mode $b$ under the TMS interaction. To satisfy the condition $r_{\mathrm{TM}}\ll1$, we set the ratio of the coupling strength to the pump detuning to $\frac{\lambda_{\mathrm{TM}}}{\delta_{\mathrm{TM}}}=\frac{2\pi\times\SI{6.6}{kHz}}{2\pi\times\SI{70}{kHz}}\cong0.094$. The laser pulse duration was $\SI{320}{\micro\second}$ and the sideband Rabi frequency was $\Omega_{\mathrm{b}}\approx2\pi\times\SI{5}{kHz}$. The mean phonon occupation of mode $b$ after laser cooling was approximately 10. Figure~\ref{figure4}(a) shows the sideband spectra obtained after Doppler cooling. The peak near $\SI{1.3}{MHz}$ corresponds to the signal transition, while the lower-frequency peak corresponds to the idler transition. Figure~\ref{figure4}(b) shows the spectra obtained after cooling only mode $a$ close to its motional ground state by resolved-sideband cooling. While both the signal and idler peaks remain visible in the RSB spectrum, the idler peak is strongly suppressed in the BSB spectrum. Using the same fitting procedure as for Fig.~\ref{figure2}, we determined the idler sideband intensity ratio from the fitted peak heights. From this ratio, we estimate the mean phonon occupation of mode $a$ to be $0.28\pm0.16$, where the uncertainty was obtained by propagating the fitting uncertainties. Independently, direct sideband spectroscopy of the mode $a$ yields a mean phonon occupation of $0.34\pm0.07$ from the RSB-to-BSB asymmetry \cite{supplemental}. These values agree within their uncertainties, demonstrating that the motional temperature of one mode can be indirectly determined through sideband spectroscopy of another mode using a TMS interaction.

In this Letter, we demonstrated the generation of Bogoliubov modes and their sideband spectroscopy through parametric pumping of a single trapped ion. Under a SMS interaction, we observed the splitting of signal and idler sidebands and revealed their reversed transition selection rules by cooling the ion close to its motional ground state. Furthermore, by combining the signal and idler transitions in an interferometric sequence, we observed quantum interference controlled by the phase of the parametric pump. We also demonstrated indirect motional thermometry using a TMS interaction, in which the mean phonon occupation of one motional mode was inferred from sideband spectroscopy of the other. These results establish trapped-ion motion as a platform for probing the quantum properties of Floquet-engineered Bogoliubov modes, including their transition selection rules and phase coherence. Our work opens opportunities for quantum simulation using Floquet lattices with the Floquet index as a synthetic dimension, as well as indirect thermometry of motional modes that are difficult to probe directly with lasers \cite{hannig2019towards,qi2023adiabatically} through their coupling to other ions. These results demonstrate the potential of parametric pump not only to engineer the excitation structure of quantum harmonic oscillators but also to extend the capabilities of quantum-state control and measurement.

\begin{acknowledgments}
%\section*{Acknowledgments}
We thank Lao Qifeng, JaEun Kim, and Yuta Matsumoto for fruitful discussions on ion trapping. This work has been supported by the JST Moonshot R$\&$D Program (Grant No. JPMJMS256G), JST ASPIRE (Grant No. JPMJAP2411), and JST SPRING (Grant No. JPMJSP2108).
\end{acknowledgments}

%\section*{Data Availability}
The data supporting the findings of this study are available from the corresponding author upon reasonable request.

\bibliography{apssamp}% Produces the bibliography via BibTeX.

\end{document}

\title{Supplemental Material for:
Bogoliubov-Mode Spectroscopy and Indirect Motional Thermometry via Floquet-Induced Sideband Transitions in a Trapped ion}

\maketitle
% 目次
%\tableofcontents

\section{Theory of Motional States under the SMS Interaction}

\subsection{Hamiltonian of a Trapped Ion under Parametric pumping}

To theoretically describe the effect of parametric pumping on the motional state of a trapped ion and the resulting sideband transitions, we consider a system in which a parametric pump and a laser field are applied simultaneously. We model the internal states of the ion as a two-level system and consider a single harmonic motional mode. The total Hamiltonian consists of the free Hamiltonian, the parametric pump interaction, and the laser interaction, which can be expressed as
\begin{equation}
\hat{H}(t)=\hat{H}_0+\hat{H}_p(t)+\hat{H}_L(t).
\end{equation}
The free Hamiltonian is given by
\begin{equation}
\hat{H}_0=\frac{\hbar\omega_0}{2}\hat{\sigma_{z}}
+\hbar\omega_x \hat{a}^\dagger \hat{a}.
\end{equation}
We next consider the parametric pump interaction arising from the temporal modulation of the trapping potential. Since the potential energy of a harmonic oscillator is proportional to the square of its position, periodic modulation of the trapping strength gives rise to an interaction proportional to the square of the motional position operator. This interaction can be expressed as
\begin{equation}
\label{eq:parametric drive term}
\hat{H}_p(t)=\hbar\lambda
\cos(\omega_{\mathrm{p}}t-\phi_{\mathrm{p}})(\hat{a}+\hat{a}^\dagger)^2.
\end{equation}
This interaction contains terms that create or annihilate two phonons. By setting the pumping frequency close to twice the natural frequency of the motional mode, these two-phonon processes can be resonantly excited. When the pumping frequency is detuned from this resonance, the interaction between the parametric pump and the motional mode modifies the eigenmodes of the system, giving rise to Bogoliubov modes. The coupling between the internal and motional states of the ion is induced by the laser field. Expanding the laser-ion interaction to first order in the Lamb--Dicke parameter and retaining the terms that change the motional state, we obtain
\begin{equation}
\hat{H}_{\mathrm{L}}(t)=i\hbar \frac{\eta_{x}\Omega_{0}}{2}\hat{\sigma_+}
(\hat{a}+\hat{a}^\dagger)e^{-i(\omega_{\mathrm{L}}t+\phi_{\mathrm{L}})}
+\mathrm{H.c.}
\end{equation}
To understand the sideband transitions in this periodically driven system, we first need to determine the structure of the motional states formed under parametric pumping. In particular, the eigenstates of a time-periodic Hamiltonian are described by Floquet states characterized by quasienergies, rather than by the conventional energy eigenstates of a time-independent Hamiltonian. Therefore, we first consider $\hat{H}_0+\hat{H}_{\mathrm{p}}(t)$ in the absence of the laser interaction and subsequently discuss the sideband transitions induced by the laser field.

\subsection{Floquet Theorem}

Under parametric pumping, the periodic modulation of the trapping potential introduces a time dependence into the Hamiltonian. Consequently, the conventional description in terms of the eigenstates of a time-independent Hamiltonian cannot be directly applied. However, since the parametric pump has a period
\begin{equation}
T_p=\frac{2\pi}{\omega_{\mathrm{p}}}
\end{equation}
the Hamiltonian satisfies
\begin{equation}
\hat{H}(t+T_p)=\hat{H}(t)
\end{equation}
where the laser interaction is excluded. Such periodically driven quantum systems can be described using Floquet theory, which allows the time-dependent Schr\"odinger equation to be recast as a time-independent eigenvalue problem in an extended Hilbert space. According to Floquet's theorem, solutions to the Schr\"odinger equation for a periodic Hamiltonian can be written as
\begin{equation}
|\Psi_c(t)\rangle
=e^{-i\varepsilon_{\mathrm{c}} t/\hbar}
|u_{\mathrm{c}}(t)\rangle
\end{equation}
where \(\varepsilon_{\mathrm{c}}\) is the quasienergy and \(|u_{\mathrm{c}}(t)\rangle\) is a periodic function satisfying
\begin{equation}
|u_{\mathrm{c}}(t+T_p)\rangle=|u_{\mathrm{c}}(t)\rangle.
\end{equation}
In this representation, the time evolution of the quantum state is separated into a phase factor determined by the quasienergy ($=e^{-i\varepsilon_{\mathrm{c}} t/\hbar}$) and a periodic time dependence synchronized with the external drive ($|u_{\mathrm{c}}(t)\rangle$). The quasienergy plays a role analogous to that of an energy eigenvalue in a time-independent system and characterizes the evolution of the state under periodic driving. Substituting this solution into the time-dependent Schr\"odinger equation yields
\begin{equation}
\left(
\hat{H}(t)-i\hbar\frac{\partial}{\partial t}
\right)|u_{\mathrm{c}}(t)\rangle
=\varepsilon_{\mathrm{c}}|u_{\mathrm{c}}(t)\rangle
\end{equation}
where
\begin{equation}
\hat{H}_{\mathrm F}
=\hat{H}(t)-i\hbar\frac{\partial}{\partial t}
\end{equation}
is the Floquet Hamiltonian. Thus, solving the time-dependent Schr\"odinger equation is reduced to an eigenvalue problem for the Floquet Hamiltonian acting on time-periodic functions. Suppose that a Floquet eigenstate satisfies
\begin{equation}
\hat{H}_{\mathrm F}|u_{\mathrm{c}}(t)\rangle
=\varepsilon_{\mathrm{c}}|u_{\mathrm{c}}(t)\rangle.
\end{equation}
For an arbitrary integer $m$, we define another periodic function as
\begin{equation}
|u_{{\mathrm{c}},m}(t)\rangle
=e^{im\omega_{\mathrm p}t}|u_{\mathrm{c}}(t)\rangle.
\end{equation}
Applying the Floquet Hamiltonian to this function gives
\begin{align}
\hat{H}_{\mathrm F}|u_{{\mathrm{c}},m}(t)\rangle &=
\left(\hat{H}(t)-i\hbar\frac{\partial}{\partial t}\right)e^{im\omega_{\mathrm p}t}|u_{\mathrm{c}}(t)\rangle\nonumber\\
&=e^{im\omega_{\mathrm p}t}\left(\hat{H}(t)-i\hbar\frac{\partial}{\partial t}+m\hbar\omega_{\mathrm p}\right)|u_{\mathrm{c}}(t)\rangle\nonumber\\
&=\left(\varepsilon_{\mathrm{c}}+m\hbar\omega_{\mathrm p}\right)|u_{{\mathrm{c}},m}(t)\rangle.
\end{align}
Therefore, the quasienergies exhibit the structure
\begin{equation}
\varepsilon_{{\mathrm{c}},m}=\varepsilon_{\mathrm{c}}+m\hbar\omega_{\mathrm p}.
\end{equation}
Unlike the energy eigenvalues of a time-independent Hamiltonian, quasienergies are not uniquely defined, since values differing by integer multiples of the drive energy quantum $\hbar\omega_{\mathrm p}$ describe the same physical state. Here, the integer $m$ is the Floquet index that distinguishes these different representations of the quasienergy. To check this equivalence, we consider the corresponding time-dependent states, which can be expressed as
\begin{align}
|\Psi_{{\mathrm{c}},m}(t)\rangle&=e^{-i\varepsilon_{{\mathrm{c}},m}t/\hbar}|u_{{\mathrm{c}},m}(t)\rangle\nonumber\\
&=e^{-i(\varepsilon_{\mathrm{c}}+m\hbar\omega_{\mathrm p})t/\hbar}e^{im\omega_{\mathrm p}t}|u_{\mathrm{c}}(t)\rangle\nonumber\\
&=e^{-i\varepsilon_{\mathrm{c}} t/\hbar}|u_{\mathrm{c}}(t)\rangle.
\end{align}
The additional phase factor arising from the quasienergy shift is exactly canceled by the phase factor introduced into the periodic function. Consequently, the same time-dependent physical state is obtained regardless of the integer $m$. Thus, quasienergies differing by integer multiples of $\hbar\omega_{\mathrm p}$ do not correspond to distinct physical states but represent mathematically equivalent descriptions of the same state.

\subsection{Bogoliubov Transformation}

To eliminate the time dependence of the parametric pump, we first introduce a reference frame rotating at $\omega_{\mathrm{p}}/2$. This choice is motivated by the fact that the two-phonon processes induced by the parametric pump become resonant when the pumping frequency \(\omega_{\mathrm{p}}\) approaches twice the motional frequency \(2\omega_x\). Transforming into the frame rotating at \(\omega_{\mathrm{p}}/2\) and applying the rotating-wave approximation, we obtain
\begin{equation}
\hat{H}_{\mathrm{rot}}
=
\hbar\delta \hat{a}^\dagger \hat{a}+
\frac{\hbar\lambda}{2}
\left(
e^{i\phi_{\mathrm{p}}}\hat{a}^{\dagger2}
+e^{-i\phi_{\mathrm{p}}}\hat{a}^2
\right)
\end{equation}
where $\delta=\omega_x-\frac{\omega_{\mathrm{p}}}{2}$ is the detuning of the motional frequency from half the parametric pump frequency. The first term represents the free energy of the motional mode in the rotating frame, while the second term describes the parametric interaction responsible for phonon pair creation and annihilation. Since this Hamiltonian is time independent, its eigenmodes and eigenfrequencies can be determined directly. In the following, we assume the stable regime $\delta>\lambda>0$, where the parametric coupling strength is smaller than the detuning. This condition prevents parametric instability, in which the motional amplitude grows exponentially with time. In this stable regime, the motional dynamics under parametric pumping can be described in terms of a new harmonic mode. To determine this eigenmode, we introduce a new bosonic operator \(\hat{c}\) through the transformation
\begin{equation}
\hat{a}=u\hat{c}+v\hat{c}^\dagger.
\end{equation}
This is known as the Bogoliubov transformation, which expresses the annihilation operator of the original motional mode as a linear combination of the annihilation and creation operators of a new mode. Choosing $u=\cosh r,v=e^{i\phi_{\mathrm{p}}}\sinh r$, the coefficients satisfy $|u|^2-|v|^2=1$, ensuring that the new operators \(\hat{c}\) and \(\hat{c}^\dagger\) obey the canonical bosonic commutation relation. The parameter \(r\) determines the degree of mixing between the creation and annihilation operators and characterizes the squeezing induced by the parametric pump. The pump phase \(\phi_{\mathrm{p}}\) determines their relative phase and controls the squeezing orientation. Substituting the Bogoliubov transformation into the Hamiltonian, we choose \(r\) such that the terms describing pair creation and annihilation of the new bosonic excitations vanish. The condition for eliminating these off-diagonal terms is $\tanh(2r)=-\frac{\lambda}{\delta}$. Under this condition, the motional Hamiltonian is diagonalized as
\begin{equation}
\hat{H}_{\mathrm{rot}}=\hbar\Omega \hat{c}^\dagger \hat{c}+\mathrm{const.}
\end{equation}
where $\Omega=\sqrt{\delta^2-\lambda^2}$. This result shows that parametric pumping modifies the eigenfrequency of the original motional mode, giving rise to a new eigenmode with frequency \(\Omega\) in the rotating frame. Here, \(\hat{c}^\dagger,\hat{c}\) are the creation and annihilation operators of Bogoliubov phonons, and we define the corresponding number operator as $\hat{N}=\hat{c}^\dagger \hat{c}$. Bogoliubov phonons represent the excitation quanta of the eigenmode formed under parametric pumping. Since the creation and annihilation operators of the original motional mode are expressed as linear combinations of the Bogoliubov operators, the Bogoliubov phonon number states generally differ from the number states of the original motional mode. This difference reflects the squeezing of the motional states induced by the parametric pump. Thus, the Bogoliubov transformation allows the motional dynamics under parametric pumping to be described as an effective harmonic oscillator with frequency \(\Omega\). It is important to note that \(\Omega\) is the eigenfrequency of the Bogoliubov mode in the frame rotating at $\omega_{\mathrm{p}}/2$ and should be distinguished from the Floquet quasienergy spacing in the laboratory frame. The transformation from the rotating frame to the laboratory frame is given by \(R(t)=\exp[-i(\omega_p/2)\hat{a}^\dagger \hat{a}t]\). Considering the time evolution over one pump period \(T_p=2\pi/\omega_p\), we obtain the quasienergies
\begin{equation}
\varepsilon_{\mathrm{c},m}
=\varepsilon_{\mathrm{c}}+m\hbar\omega_{\mathrm p}
=\hbar N\left(
\frac{\omega_{\mathrm p}}{2}+\Omega
\right)
+m\hbar\omega_{\mathrm p}+C.
\end{equation}
Therefore, the motional states under parametric pumping can be labeled by the Bogoliubov phonon number $N$ and the Floquet index $m$. Including the energy of the internal electronic state of the ion, the quasienergies of the full system are given by
\begin{equation}
\label{eq:floquet energy sms}
\mathcal E(s,N;m)=E_s+\varepsilon_{\mathrm{c},m}
=E_s+\hbar N\left(\frac{\omega_{\mathrm{p}}}{2}+\Omega\right)
+m\hbar\omega_{\mathrm{p}} +C
\end{equation}
where $E_s$ denotes the energy of the internal electronic state $s$. In the following, we denote the corresponding eigenstates by
\begin{equation}
|g,N;m\rangle,\qquad |e,N;m\rangle
\end{equation}
to specify the internal electronic state, Bogoliubov phonon number, and Floquet index.

\subsection{Laser Interaction in Terms of Bogoliubov Operators}

Laser-induced sideband transitions arise from the coupling between the internal electronic and motional states of the ion. In particular, in the Lamb--Dicke regime, the motional-state-dependent part of the laser interaction is proportional to the position operator of the ion. Therefore, to understand sideband transitions under parametric pumping, it is necessary to express the laboratory-frame position operator in terms of the creation and annihilation operators of Bogoliubov phonons. The first-order laser sideband interaction is given by
\begin{equation}
\hat{H}_{\mathrm{L}}(t)=i\hbar \frac{\eta_x\Omega}{2}\sigma_+
(\hat{a}_{\mathrm{lab}}+\hat{a}_{\mathrm{lab}}^\dagger)
e^{-i(\omega_{\mathrm{L}}t+\phi_{\mathrm{L}})}
+\mathrm{H.c.}
\end{equation}
where $\hat{a}_{\mathrm{lab}}$ and $\hat{a}_{\mathrm{lab}}^\dagger$ denote the annihilation and creation operators of the motional mode in the laboratory frame, respectively. Since the laser interaction couples to the motional state through these operators, their time dependence determines the resonance conditions for the sideband transitions. The Bogoliubov operators introduced in the previous subsection are defined in a frame rotating at $\omega_{\mathrm{p}}/2$. Thus, to describe the laser interaction in terms of the Bogoliubov operators, we first consider the transformation between the laboratory and rotating frames. The laboratory-frame annihilation operator is related to the rotating-frame operator by
\begin{equation}
\hat{a}_{\mathrm{lab}}(t)
=e^{-i\omega_{\mathrm{p}}t/2}\hat{a}(t).
\end{equation}
This relation shows that the motional operator in the rotating frame acquires a time-dependent phase factor corresponding to half the pump frequency. Furthermore, the rotating-frame operator $\hat{a}$ can be expressed as a linear combination of the Bogoliubov phonon annihilation operator $\hat{c}$ and creation operator $\hat{c}^\dagger$. Substituting the Bogoliubov transformation gives
\begin{equation}
\hat{a}_{\mathrm{lab}}(t)
=e^{-i\omega_{\mathrm{p}}t/2}(u\hat{c}(t)+v\hat{c}^\dagger(t)).
\end{equation}
This expression shows that the laboratory-frame annihilation operator contains contributions from both the annihilation and creation of Bogoliubov phonons. This reflects the mixing of motional states induced by the parametric pump, whereby the annihilation operator of the original motional mode couples to processes that both decrease and increase the Bogoliubov phonon number. Since the position operator appearing in the laser interaction is proportional to the sum of the annihilation and creation operators, it can be written as
\begin{eqnarray}
\hat{a}_{\mathrm{lab}}(t)+\hat{a}_{\mathrm{lab}}^\dagger(t)
={}&e^{-i\omega_{\mathrm{p}}t/2}(u\hat{c}(t)+v\hat{c}^\dagger(t))\nonumber\\
&+e^{i\omega_{\mathrm{p}}t/2}(u^*\hat{c}^\dagger(t)+v^*\hat{c}(t)).
\end{eqnarray}
To identify the time dependence of each term, we consider the free evolution of the Bogoliubov mode. From the diagonalized Hamiltonian obtained in the previous subsection, the time evolution of the Bogoliubov operators is given by
\begin{equation}
\hat{c}(t)=\hat{c} e^{-i\Omega t},
\qquad
\hat{c}^\dagger(t)=\hat{c}^\dagger e^{i\Omega t}.
\end{equation}
Substituting these expressions yields
\begin{eqnarray}
\label{eq:position operator of bogoliubov mode}
\hat{a}_{\mathrm{lab}}(t)+\hat{a}_{\mathrm{lab}}^\dagger(t)
={}&u \hat{c}e^{-i(\omega_{\mathrm{p}}/2+\Omega)t}\nonumber\\
&+v \hat{c}^\dagger e^{-i(\omega_{\mathrm{p}}/2-\Omega)t}\nonumber\\
&+u^*\hat{c}^\dagger e^{i(\omega_{\mathrm{p}}/2+\Omega)t}\nonumber\\
&+v^*\hat{c}e^{i(\omega_{\mathrm{p}}/2-\Omega)t}.
\end{eqnarray}
Equation~(\ref{eq:position operator of bogoliubov mode}) contains four distinct components with positive and negative frequencies, corresponding to four laser-induced sideband transitions. In particular, the components at $\omega_{\mathrm{s}}=\omega_{\mathrm{p}}/2+\Omega$ and $\omega_{\mathrm{i}}=\omega_{\mathrm{p}}/2-\Omega$ are referred to as the signal and idler, respectively. These are not independent motional modes but rather different frequency components of a single Bogoliubov mode in the laboratory frame. Importantly, the signal and idler components are associated with different Bogoliubov phonon creation and annihilation processes. In conventional sideband spectroscopy, the RSB and BSB transitions correspond to the annihilation and creation of motional quanta, respectively. However, after the Bogoliubov transformation, the annihilation operator contains both Bogoliubov phonon creation and annihilation operators associated with different frequency components. Consequently, the sign of the laser detuning alone no longer determines whether the Bogoliubov phonon number increases or decreases. To examine this relation, we define the laser detuning as $\Delta_{\mathrm{L}}=\omega_{\mathrm{L}}-\omega_0$. By comparing the time-dependent phase factor in the laser interaction with each frequency component in Eq.~(\ref{eq:position operator of bogoliubov mode}), the resonance conditions for the sideband transitions can be identified by requiring the corresponding time-dependent phases to cancel. Table~\ref{tab:Signalおよびidlerのサイドバンド遷移} summarizes the laser detunings, corresponding operators, and changes in the Bogoliubov phonon number for the four sideband transitions. These laser-induced sideband transitions not only change the Bogoliubov phonon number together with the internal electronic state but can also be described in terms of changes in the Floquet index associated with their resonance conditions. In the next subsection, using Eq.~(\ref{eq:floquet energy sms}) derived in the previous subsection and the notation $|g,N;m\rangle$, we show how these sideband transitions can be understood as transitions between states in the Floquet quasienergy structure.
\begin{table}
    \centering
    \caption{Signal and idler sideband transitions}
    \label{tab:Signalおよびidlerのサイドバンド遷移}
    \begin{tabular}{lccc}
        \hline
        Transition & $\Delta_{\mathrm{L}}$ & Operator & $\Delta N$ \\
        \hline
        Signal RSB & $-\omega_{\mathrm p}/2-\Omega$ & $c$ & $-1$ \\
        Signal BSB & $+\omega_{\mathrm p}/2+\Omega$ & $c^\dagger$ & $+1$ \\
        Idler RSB  & $-\omega_{\mathrm p}/2+\Omega$ & $c^\dagger$ & $+1$ \\
        Idler BSB  & $+\omega_{\mathrm p}/2-\Omega$ & $c$ & $-1$ \\
        \hline
    \end{tabular}
\end{table}
\noindent

\subsection{Signal BSB and RSB Transitions}

We first consider the signal sideband transitions from the perspective of Floquet quasienergies. As discussed in the previous subsection, the signal sidebands follow the conventional selection rules of a harmonic oscillator, where the BSB and RSB transitions correspond to the creation and annihilation of Bogoliubov phonons, respectively. The signal BSB transition creates one Bogoliubov phonon, resulting in $N\rightarrow N+1$.
In this transition, the internal electronic state of the ion changes from the ground state to the excited state, while the Bogoliubov phonon number increases by one. The corresponding quasienergy difference is given by
\begin{eqnarray}
\label{eq:quasi energy difference}
\Delta\mathcal  E&=\mathcal E_{e,N+1;m'}-\mathcal E_{g,N;m}\nonumber\\
&=\hbar\omega_0+
\hbar\left(\frac{\omega_{\mathrm{p}}}{2}+\Omega\right)+\Delta m\hbar \omega_{\mathrm{p}}
\end{eqnarray}
where $\Delta m$ denotes the change in the Floquet index associated with the transition. The energy supplied by the laser, $\hbar\times[\omega_0+\left(\frac{\omega_{\mathrm{p}}}{2}+\Omega\right)]$, matches this quasienergy difference when $\Delta m=0$. Therefore, the signal BSB transition changes only the internal electronic state and the Bogoliubov phonon number while preserving the Floquet index. This transition can be expressed as
\begin{equation}
|g,N;m\rangle
\rightarrow
|e,N+1;m\rangle.
\end{equation}
Similarly, the signal RSB transition annihilates one Bogoliubov phonon while exciting the internal electronic state. Since energy is removed from the motional degree of freedom, the corresponding laser resonance frequency is lower than the internal electronic transition frequency. The quasienergy difference is
\begin{eqnarray}
\Delta\mathcal E
&=\mathcal E_{e,N-1;m}
-\mathcal E_{g,N,m}\nonumber\\
&=\hbar\omega_0-
\hbar\left(\frac{\omega_{\mathrm{p}}}{2}+\Omega\right).
\end{eqnarray}
The energy supplied by the laser, $\hbar\times[\omega_0-\left(\frac{\omega_{\mathrm{p}}}{2}+\Omega\right)]$, matches this quasienergy difference for $\Delta m=0$. Thus, the signal RSB transition is expressed as
\begin{equation}
|g,N;m\rangle
\rightarrow
|e,N-1;m\rangle.
\end{equation}
Therefore, the signal sideband transitions can be understood as processes that change the Bogoliubov phonon number by one while preserving the Floquet index.

\subsection{Idler RSB Transition}
\label{title:Idlerレッドサイドバン遷移}

Next, we consider the idler sideband transitions from the perspective of Floquet quasienergies. As discussed above, the mixing of creation and annihilation operators through the Bogoliubov transformation gives rise to selection rules that differ from those of conventional sideband transitions. In particular, the idler RSB transition creates a Bogoliubov phonon even though the laser frequency is lower than the internal electronic transition frequency. This characteristic can be understood by considering changes in the Floquet index. Since the idler RSB transition creates one Bogoliubov phonon, we have $\Delta N=+1$ and the laser resonance frequency is given by
\begin{equation}
\omega_{\mathrm{L}}
=\omega_0-\frac{\omega_{\mathrm{p}}}{2}+\Omega.
\end{equation}
This resonance occurs at a frequency below the internal electronic transition frequency by the idler frequency. However, since the creation of a Bogoliubov phonon requires energy, the resonance condition cannot be explained by considering only the changes in the internal electronic state and the Bogoliubov phonon number. We therefore evaluate the quasienergy difference between the initial and final states, including the change in the Floquet index. The quasienergy difference is given by
\begin{equation}
\Delta\mathcal E
={}\hbar\omega_0
+\hbar\left(\frac{\omega_{\mathrm{p}}}{2}+\Omega\right)
+\Delta m\,\hbar\omega_{\mathrm{p}}.
\end{equation}
For a resonant laser-induced transition, this quasienergy difference must match the energy of the laser photon. Comparing the laser resonance frequency with the quasienergy difference therefore gives
\begin{equation}
\frac{\omega_{\mathrm{p}}}{2}+\Omega+\Delta m\,\omega_{\mathrm{p}}
=-\frac{\omega_{\mathrm{p}}}{2}+\Omega
\end{equation}
which yields $\Delta m=-1$. This result indicates that the idler RSB transition can be described as a process in which the creation of a Bogoliubov phonon is accompanied by a decrease of one in the Floquet index. Thus, the idler RSB transition is expressed as
\begin{equation}
|g,N;m\rangle
\rightarrow
|e,N+1;m-1\rangle.
\end{equation}
In the idler RSB transition, the increase in quasienergy associated with Bogoliubov phonon creation is offset by the quasienergy shift corresponding to the decrease in the Floquet index. Consequently, although the transition increases the Bogoliubov phonon number, resonance occurs at a laser frequency below the internal electronic transition frequency. This provides an interpretation of the characteristic selection rule of the idler sideband in terms of Floquet quasienergies.

\subsection{Idler BSB Transition}
\label{title:Idlerブルーサイドバンド遷移}

Next, We consider the idler BSB transition. Since this transition annihilates one Bogoliubov phonon, $\Delta N=-1$, and the laser resonance frequency is given by
\begin{equation}
\omega_{\mathrm{L}}
=\omega_0+\frac{\omega_{\mathrm{p}}}{2}-\Omega.
\end{equation}
In this transition, the internal electronic state changes from the ground state to the excited state, while the Bogoliubov phonon number decreases by one. Therefore, if only the change in the phonon number is considered, the quasienergy difference becomes smaller than the internal electronic excitation energy. However, since the actual laser resonance frequency is higher than the internal electronic transition frequency, the change in the Floquet index must also be taken into account. The Floquet quasienergy difference is given by
\begin{equation}
\Delta\mathcal E
=\hbar\omega_0
-\hbar\left(\frac{\omega_{\mathrm{p}}}{2}+\Omega\right)
+\Delta m\,\hbar\omega_{\mathrm{p}}.
\end{equation}
Here, the second term represents the decrease in quasienergy associated with the annihilation of one Bogoliubov phonon, while the third term accounts for the change in the Floquet index. For the laser-induced transition to be resonant, this quasienergy difference must match the energy of the laser photon. Thus,
\begin{equation}
-\left(\frac{\omega_{\mathrm{p}}}{2}+\Omega\right)
+\Delta m\,\omega_{\mathrm{p}}
=\frac{\omega_{\mathrm{p}}}{2}-\Omega
\end{equation}
which yields $\Delta m=+1$. This indicates that the decrease in quasienergy associated with Bogoliubov phonon annihilation is accompanied by a quasienergy shift arising from an increase in the Floquet index. Therefore, the idler BSB transition can be expressed as
\begin{equation}
|g,N;m\rangle
\rightarrow
|e,N-1;m+1\rangle.
\end{equation}
Thus, the idler BSB transition can be described as a process in which the Bogoliubov phonon number decreases by one while the Floquet index increases by one. This contrasts with the idler RSB transition, for which $\Delta N=+1$ and $\Delta m=-1$. Although the changes in the Bogoliubov phonon number and Floquet index have opposite signs for these two transitions, both exhibit phonon creation and annihilation selection rules that are reversed compared with conventional sideband transitions. The Floquet quasienergy framework therefore provides a unified description of the characteristic sideband transitions associated with the idler component.

\subsection{Summary of the Four Sideband Transitions}

Based on the above results, the signal and idler sideband transitions in the stable regime with positive detuning can be described within a unified framework in terms of changes in the internal electronic state, Bogoliubov phonon number, and Floquet index. The signal sideband transitions involve the creation or annihilation of Bogoliubov phonons without changing the Floquet index. In contrast, the idler sideband transitions involve changes in both the Bogoliubov phonon number and the Floquet index. These four transitions are summarized as follows
\begin{eqnarray}
\mathrm{Signal\ BSB}:\quad&
|g,N;m\rangle\rightarrow|e,N+1;m\rangle,\nonumber\\
\mathrm{Signal\ RSB}:\quad&
|g,N;m\rangle\rightarrow|e,N-1;m\rangle,\nonumber\\
\mathrm{Idler\ RSB}:\quad&
|g,N;m\rangle\rightarrow|e,N+1;m-1\rangle,\nonumber\\
\mathrm{Idler\ BSB}:\quad&
|g,N;m\rangle\rightarrow|e,N-1;m+1\rangle.\nonumber
\end{eqnarray}
For the signal sidebands, as in conventional sideband transitions, the BSB and RSB transitions correspond to the creation and annihilation of Bogoliubov phonons, respectively. In contrast, for the idler sidebands, the RSB transition creates a Bogoliubov phonon, whereas the BSB transition annihilates one, exhibiting selection rules that are reversed compared with conventional sideband transitions. Furthermore, the resonance conditions for the idler RSB and BSB transitions are satisfied by decreasing and increasing the Floquet index by one, respectively. Thus, the Floquet quasienergy framework provides a unified description of the signal and idler sideband structures induced by parametric pumping in terms of changes in the Bogoliubov phonon number and Floquet index.

\section{Theory of Indirect Motional Thermometry under the TMS Interaction}

\subsection{Bogoliubov Transformation under the TMS Interaction}

We introduce a rotating frame at half the pump frequency for both motional modes. Under the rotating-wave approximation, the Hamiltonian becomes
\begin{equation}
H_{\mathrm{rot}}=\hbar\delta_x \hat{a}^\dagger \hat{a} + \hbar\delta_y \hat{b}^\dagger \hat{b} + \hbar \frac{\lambda_{\mathrm{TM}}}{2} \left(e^{i\phi_{\mathrm{p}}}\hat{a}^\dagger \hat{b}^\dagger + e^{-i\phi_{\mathrm{p}}}\hat{a}\hat{b} \right)
\end{equation}
where
\begin{equation}
\delta_x=\omega_x-\frac{\omega_{\mathrm{p}}}{2},
\qquad
\delta_y=\omega_y-\frac{\omega_{\mathrm{p}}}{2}.
\end{equation}
We further define the detuning from the sum frequency and the frequency difference between the two modes as
\begin{equation}
\delta_{\mathrm{TM}}=\omega_x+\omega_y-\omega_{\mathrm{p}},
\qquad
\Delta_{xy}=\omega_x-\omega_y.
\end{equation}
The Hamiltonian can then be rewritten as
\begin{equation}
H_{\mathrm{rot}} = \hbar\frac{\delta_{\mathrm{TM}}}{2}(\hat{a}^\dagger \hat{a}+\hat{b}^\dagger \hat{b})+\hbar\frac{\Delta_{xy}}{2} (\hat{a}^\dagger \hat{a}-\hat{b}^\dagger \hat{b}) +\hbar \frac{\lambda_{\mathrm{TM}}}{2} \left(e^{i\phi_{\mathrm{p}}}\hat{a}^\dagger \hat{b}^\dagger+ e^{-i\phi_{\mathrm{p}}}\hat{a}\hat{b}\right).
\end{equation}
Since $\hat{a}^\dagger \hat{a}-\hat{b}^\dagger \hat{b}$ commutes with the TMS interaction, the term associated with the frequency difference between the modes is unaffected by the pair creation and annihilation processes. In contrast, the term proportional to the sum of the phonon numbers is coupled by the parametric interaction. The pair creation and annihilation terms can therefore be eliminated through a Bogoliubov transformation. In the following, we assume the stable regime $\delta_{\mathrm{TM}}>\lambda_{\mathrm{TM}}>0$. This condition corresponds to a pump frequency below the sum of the two motional frequencies, with a parametric coupling strength below the instability threshold. In this regime, the motional states of the two modes can be described in terms of new Bogoliubov modes. Introducing the bosonic operators $\hat{d}_{1}$ and $\hat{d}_{2}$, we perform the transformation
\begin{equation}
\hat{a}=u_{\mathrm{TM}}\hat{d}_{1}+v_{\mathrm{TM}}\hat{d}_{2}^\dagger,
\qquad
\hat{b}=u_{\mathrm{TM}}\hat{d}_{2}+v_{\mathrm{TM}}\hat{d}_{1}^\dagger.
\end{equation}
Unlike the SMS case, the annihilation operator of the original mode $\hat{a}$ contains the creation operator of the other Bogoliubov mode $\hat{d}_{2}$. Similarly, the annihilation operator of the original mode $\hat{b}$ contains the creation operator of the Bogoliubov mode $\hat{d}_{1}$. This indicates that TMS mixes excitations of the two distinct motional modes. Taking $u_{\mathrm{TM}}=\cosh r_{\mathrm{TM}}$ and $v_{\mathrm{TM}}=e^{i\phi_{\mathrm{p}}}\sinh r_{\mathrm{TM}}$, the condition $|u_{\mathrm{TM}}|^2-|v_{\mathrm{TM}}|^2=1$ is satisfied, ensuring that the new operators obey the canonical bosonic commutation relations. Substituting the Bogoliubov transformation into the Hamiltonian and choosing $r_{\mathrm{TM}}$ such that the terms proportional to $\hat{d}_{1}^\dagger \hat{d}_{2}^\dagger$ and $\hat{d}_{1}\hat{d}_{2}$ vanish, we obtain
$\tanh(2r_{\mathrm{TM}})=-\frac{\lambda_{\mathrm{TM}}}{\delta_{\mathrm{TM}}}$.
Under this condition, the Hamiltonian is diagonalized as
\begin{equation}
H_{\mathrm{rot}}
=
\hbar\Omega_{1} \hat{d}_{1}^\dagger \hat{d}_{1}
+
\hbar\Omega_{2} \hat{d}_{2}^\dagger \hat{d}_{2}
+
\mathrm{const.}
\end{equation}
where
\begin{equation}
\Omega_{1}=\Omega_{\mathrm{TM}}+\frac{\Delta_{xy}}{2},
\qquad
\Omega_{2}=\Omega_{\mathrm{TM}}-\frac{\Delta_{xy}}{2}
\end{equation}
and
\begin{equation}
\Omega_{\mathrm{TM}}=\frac{1}{2}\sqrt{\delta_{\mathrm{TM}}^2-\lambda_{\mathrm{TM}}^2}.
\end{equation}
These results show that TMS mixes the original motional modes, giving rise to two Bogoliubov modes $\hat{d}_{1}$ and $\hat{d}_{2}$. Their eigenfrequencies in the rotating frame depend on the frequency difference $\Delta_{xy}$ between the original modes and on $\Omega_{\mathrm{TM}}$, which is determined by the parametric coupling. We define the Bogoliubov phonon number operators as
\begin{equation}
\hat{N}_{1}=\hat{d}_{1}^\dagger \hat{d}_{1},
\qquad
\hat{N}_{2}=\hat{d}_{2}^\dagger \hat{d}_{2}.
\end{equation}
These operators describe the excitation numbers of the two eigenmodes under parametric driving. Since the creation and annihilation operators of the original motional modes are expressed as linear combinations of operators associated with different Bogoliubov modes, the Bogoliubov phonon number states generally differ from the number states of the original two modes. This difference reflects the squeezing and quantum correlations generated between the two modes. Here, $\Omega_{1}$ and $\Omega_{2}$ are the eigenfrequencies in the frame rotating at half the pump frequency and should be distinguished from the excitation spacings in the Floquet quasienergy structure in the laboratory frame. For one pump period $T_{\mathrm{p}}=2\pi/\omega_{\mathrm{p}}$, the quasienergies obtained from the time evolution over one period are given by
\begin{equation}
\varepsilon_{\mathrm{c},m}
=\varepsilon_{\mathrm{c}}+m\hbar\omega_{\mathrm p}
=\hbar N_1\left(\frac{\omega_{\mathrm{p}}}{2}+\Omega_1\right)
+\hbar N_2\left(\frac{\omega_{\mathrm{p}}}{2}+\Omega_2\right)
+m\hbar\omega_{\mathrm p}+C.
\end{equation}
Thus, the motional states under parametric driving can be labeled by the Bogoliubov phonon numbers $N_1$ and $N_2$ of the two modes and the Floquet index $m$. Including the energy of the internal electronic state of the ion, the quasienergy of the full system becomes
\begin{equation}
\label{eq:floquet energy tms}
\mathcal E(s,N_{1},N_{2};m)=E_s+\varepsilon_{\mathrm{c},m}
=E_s+\hbar N_1\left(\frac{\omega_{\mathrm{p}}}{2}+\Omega_1\right)
+
\hbar N_2\left(\frac{\omega_{\mathrm{p}}}{2}+\Omega_2\right)
+m\hbar\omega_{\mathrm{p}}+C.
\end{equation}
Here, $E_s$ denotes the energy of the internal electronic state $s$. In the following, we denote the corresponding eigenstates by
\begin{equation}
|g,N_{1},N_{2};m\rangle,\qquad |e,N_{1},N_{2};m\rangle
\end{equation}
to specify the internal electronic state, Bogoliubov phonon numbers, and Floquet index.

\subsection{Laser Interaction under the TMS Interaction}

We consider the case where a laser-induced sideband interaction is applied to mode $b$. To first order in the Lamb--Dicke approximation, the laser interaction is given by
\begin{equation}
H_{\mathrm{L}}(t)=i\hbar\frac{\eta_y\Omega_{0}}{2}
\hat{\sigma}_+
(\hat{b}_{\mathrm{lab}}+\hat{b}_{\mathrm{lab}}^\dagger)
e^{-i(\omega_{\mathrm{L}}t+\phi_{\mathrm{L}})}
+
\mathrm{H.c.}
\end{equation}
From the Bogoliubov transformation, we have
\begin{equation}
\hat{b}_{\mathrm{lab}}
=
e^{-i\omega_{\mathrm{p}}t/2}(u_{\mathrm{TM}}\hat{d}_2+v_{\mathrm{TM}}\hat{d}_1^\dagger).
\end{equation}
The position operator appearing in the laser interaction can therefore be expressed as
\begin{eqnarray}
\label{eq:position operator of TMS bogoliubov mode b}
\hat{b}_{\mathrm{lab}}^{\dagger} +\hat{b}_{\mathrm{lab}}
={}&u_{\mathrm{TM}}\hat{d}_2 e^{-i(\omega_{\mathrm{p}}/2+\Omega_2)t}\nonumber\\
&+v_{\mathrm{TM}}\hat{d}_1^\dagger e^{-i(\omega_{\mathrm{p}}/2-\Omega_1)t}\nonumber\\
&+u_{\mathrm{TM}}^*\hat{d}_2^\dagger e^{i(\omega_{\mathrm{p}}/2+\Omega_2)t}\nonumber\\
&+v_{\mathrm{TM}}^*\hat{d}_1 e^{i(\omega_{\mathrm{p}}/2-\Omega_1)t}.
\end{eqnarray}
Thus, the signal and idler resonance frequencies associated with the sideband transitions of mode $b$ are
\begin{equation}
\label{eq:freq of TMS bogoliubov}
\omega_{{\mathrm{s}},b}
=
\frac{\omega_{\mathrm{p}}}{2}+\Omega_2,
\qquad
\omega_{{\mathrm{i}},b}
=
\frac{\omega_{\mathrm{p}}}{2}-\Omega_1,
\end{equation}
which can also be written as
\begin{equation}
\omega_{{\mathrm{s}},b}
=
\omega_y-\frac{\delta_{\mathrm{TM}}}{2}+\Omega_{\mathrm{TM}},
\qquad
\omega_{{\mathrm{i}},b}
=
\omega_y-\frac{\delta_{\mathrm{TM}}}{2}-\Omega_{\mathrm{TM}}.
\end{equation}
These laser-induced sideband transitions not only change the Bogoliubov phonon numbers together with the internal electronic state but can also be described in terms of changes in the Floquet index associated with their resonance conditions. Using Eq.~(\ref{eq:floquet energy tms}) derived in the previous subsection and the notation $|g,N_1,N_2;m\rangle$, these sideband transitions can be understood as transitions between states in the Floquet quasienergy structure. Following the same procedure as in the SMS case, the four transitions are summarized as
\begin{eqnarray}
\mathrm{Signal\ BSB}:\quad&
|g,N_1,N_2;m\rangle
\rightarrow|e,N_1,N_2+1;m\rangle\nonumber\\
\mathrm{Signal\ RSB}:\quad&
|g,N_1,N_2;m\rangle
\rightarrow|e,N_1,N_2-1;m\rangle\nonumber\\
\mathrm{Idler\ RSB}:\quad&
|g,N_1,N_2;m\rangle
\rightarrow|e,N_1+1,N_2;m-1\rangle\nonumber\\
\mathrm{Idler\ BSB}:\quad&
|g,N_1,N_2;m\rangle
\rightarrow|e,N_1-1,N_2;m+1\rangle.
\end{eqnarray}

\subsection{Indirect Motional Thermometry Using Idler Sideband Transitions}

We first consider the idler sideband transitions coupled to mode $b$. As shown in the previous subsection, the idler RSB transition is proportional to the Bogoliubov phonon creation operator $\hat{d}_1^\dagger$, whereas the idler BSB transition is proportional to the annihilation operator $\hat{d}_1$. The corresponding transition matrix elements for a Bogoliubov phonon number state $|N_1\rangle$ are given by
\begin{equation}
\langle N_1+1|\hat{d}_1^\dagger|N_1\rangle
=
\sqrt{N_1+1}
\end{equation}
and
\begin{equation}
\langle N_1-1|\hat{d}_1|N_1\rangle
=
\sqrt{N_1},
\end{equation}
respectively. In the weak-excitation regime, the laser-induced transition strengths are proportional to the squared magnitudes of the transition matrix elements. Thus, the idler RSB and BSB transition strengths for a Bogoliubov phonon number $N_1$ are
\begin{equation}
I_{\mathrm{i,RSB}}^{(b)}
\propto
|v_{\mathrm{TM}}|^2(N_1+1)
\end{equation}
and
\begin{equation}
I_{\mathrm{i,BSB}}^{(b)}
\propto
|v_{\mathrm{TM}}|^2N_1,
\end{equation}
respectively. Here, the common Bogoliubov coefficient $|v_{\mathrm{TM}}|^2=\sinh^2r_{\mathrm{TM}}$ determines the coupling strength of the idler sidebands. Defining the mean Bogoliubov phonon number as $\bar N_1=\langle \hat{d}_1^\dagger \hat{d}_1\rangle$, the ratio of the two sideband transition strengths is
\begin{equation}
\label{eq:TMS idler intensity ratio}
R_{\mathrm{i}}^{(b)}
=
\frac{I_{\mathrm{i,BSB}}^{(b)}}
{I_{\mathrm{i,RSB}}^{(b)}}
=
\frac{\bar N_1}{\bar N_1+1}.
\end{equation}
The common Bogoliubov coefficient $|v_{\mathrm{TM}}|^2$ cancels in this ratio. We therefore obtain
\begin{equation}
\label{eq:TMS Nc from idler ratio}
\bar N_1=\frac{R_{\mathrm{i}}^{(b)}}{1-R_{\mathrm{i}}^{(b)}}.
\end{equation}
This result shows that the mean phonon number of Bogoliubov mode $d_1$ can be determined from the intensity ratio of the idler sideband transitions coupled to mode $b$. Next, we examine the relation between the Bogoliubov phonon number $\bar N_1$ and the phonon numbers of the original motional modes. The Bogoliubov transformation is given by
\begin{equation}
\hat{a}=u_{\mathrm{TM}}\hat{d}_1+v_{\mathrm{TM}}\hat{d}_2^\dagger,
\qquad
\hat{b}=u_{\mathrm{TM}}\hat{d}_2+v_{\mathrm{TM}}\hat{d}_1^\dagger.
\end{equation}
Inverting this transformation yields
\begin{equation}
\hat{d}_1=u_{\mathrm{TM}}^*\hat{a}-v_{\mathrm{TM}}\hat{b}^\dagger,
\qquad
\hat{d}_2=u_{\mathrm{TM}}^*\hat{b}-v_{\mathrm{TM}}\hat{a}^\dagger.
\end{equation}
Using $u_{\mathrm{TM}}=\cosh r_{\mathrm{TM}}$ and $v_{\mathrm{TM}}=e^{i\phi_{\mathrm{p}}}\sinh r_{\mathrm{TM}}$, we obtain
\begin{equation}
\hat{d}_1=\cosh r_{\mathrm{TM}}\,\hat{a} - e^{i\phi_{\mathrm{p}}}\sinh r_{\mathrm{TM}}\,\hat{b}^\dagger.
\end{equation}
The Bogoliubov phonon number operator can therefore be expressed as
\begin{eqnarray}
\hat{d}_1^\dagger \hat{d}_1={}&\cosh^2r_{\mathrm{TM}}\,\hat{a}^\dagger \hat{a}+
\sinh^2r_{\mathrm{TM}}\,\hat{b}\hat{b}^\dagger\nonumber\\
&-\cosh r_{\mathrm{TM}}\sinh r_{\mathrm{TM}}\left(e^{i\phi_{\mathrm{p}}}\hat{a}^\dagger \hat{b}^\dagger+e^{-i\phi_{\mathrm{p}}}\hat{a}\hat{b}\right).
\end{eqnarray}
Defining the phonon number operators of the original motional modes as $\hat{n}_a$ and $\hat{n}_b$, respectively, we obtain
\begin{eqnarray}
\label{eq:TMS Nc bare phonons}
\hat{N}_1={}&\cosh^2r_{\mathrm{TM}}\,\hat{n}_a+\sinh^2r_{\mathrm{TM}}\,(\hat{n}_b+1)\nonumber\\
&-\cosh r_{\mathrm{TM}}\sinh r_{\mathrm{TM}}\left(e^{i\phi_{\mathrm{p}}}\hat{a}^\dagger \hat{b}^\dagger+e^{-i\phi_{\mathrm{p}}}\hat{a}\hat{b}\right).
\end{eqnarray}
This expression shows that the phonon number of Bogoliubov mode $d_1$ depends not only on the phonon numbers of the original motional modes $a$ and $b$ but also on correlations between them. In particular, the last term represents phonon-pair correlations between the two motional modes and is associated with the quantum correlations generated by TMS. We now consider an initial motional state, before the application of parametric driving, in which each mode is in a thermal state or an incoherent mixture of phonon number states, satisfying
\begin{equation}
\langle \hat{a}\hat{b}\rangle=\langle \hat{a}^\dagger \hat{b}^\dagger\rangle=0.
\end{equation}
Under this condition, the correlation terms in Eq.~(\ref{eq:TMS Nc bare phonons}) vanish, and the mean Bogoliubov phonon number becomes
\begin{equation}
\label{eq:TMS Nc thermal relation}
\bar N_1=\cosh^2r_{\mathrm{TM}}\,\bar n_a+\sinh^2r_{\mathrm{TM}}\,(\bar n_b+1).
\end{equation}
Here, $\bar n_a=\langle \hat{a}^\dagger \hat{a}\rangle$ and $\bar n_b=\langle \hat{b}^\dagger \hat{b}\rangle$ denote the mean phonon numbers of the original motional modes. We further consider the weak-coupling regime $r_{\mathrm{TM}}\ll1$, where the parametric coupling is sufficiently small compared with the detuning. In this limit,
\begin{equation}
\cosh^2r_{\mathrm{TM}}\simeq1,\qquad \sinh^2r_{\mathrm{TM}}\simeq 0,
\end{equation}
and therefore
\begin{equation}
\bar N_1
\simeq
\bar n_a.
\end{equation}
Combining this result with Eq.~(\ref{eq:TMS Nc from idler ratio}), we obtain
\begin{equation}
\label{eq:indirect phonon number}
\bar n_a\simeq\frac{R_{\mathrm{i}}^{(b)}}{1-R_{\mathrm{i}}^{(b)}}.
\end{equation}
This result indicates that the mean phonon number of the original motional mode $a$ can be indirectly determined from the intensity ratio of the idler sideband transitions coupled to mode $b$. In conventional sideband thermometry, the mean phonon number is determined from the intensity ratio of the RSB and BSB transitions directly coupled to the target motional mode. Under TMS, however, the parametric interaction mixes the creation and annihilation operators of different motional modes, allowing the mean phonon number of one mode to be inferred using a laser coupled to the other mode. Furthermore, because the idler sideband transition strengths are proportional to $\sinh^2r_{\mathrm{TM}}$, reducing $r_{\mathrm{TM}}$ improves the accuracy of the weak-coupling approximation but also weakens the measurement signal. Thus, indirect motional thermometry involves a trade-off between systematic errors and the idler sideband signal strength.

\section{Two-Dimensional Spectroscopy under the TMS Interaction}

\begin{figure}
    \includegraphics[keepaspectratio, width=\textwidth]{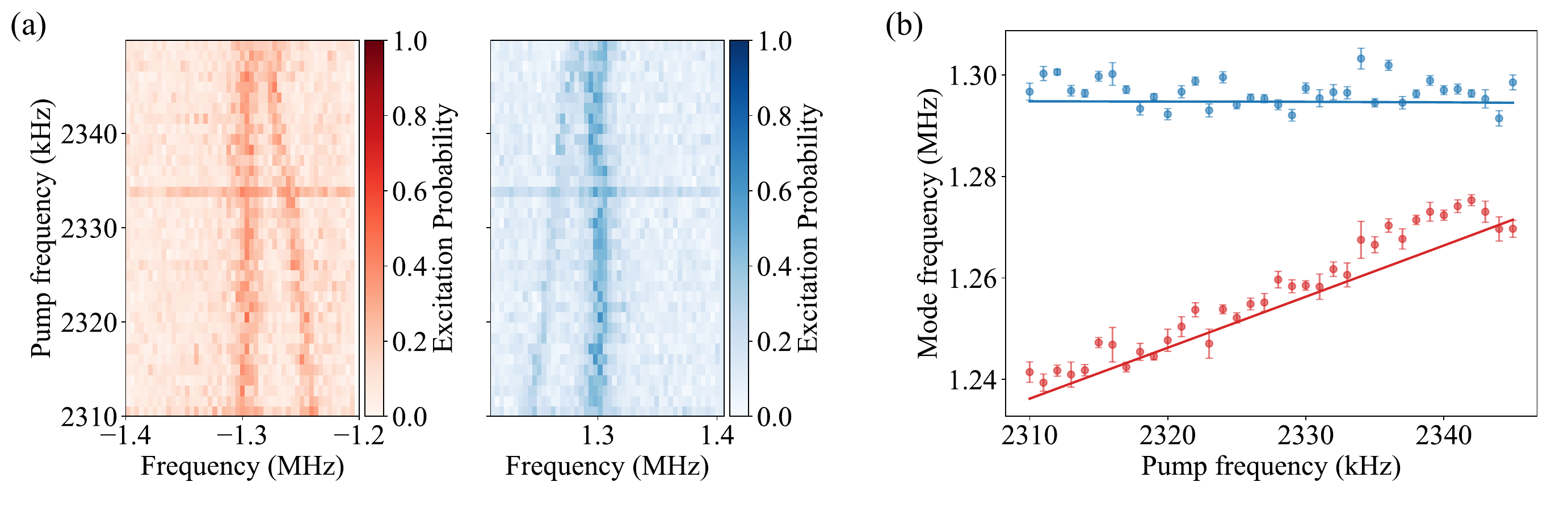}
    \caption[figureS1]{Spectroscopy of Bogoliubov modes under the TMS interaction. (a) Two-dimensional excitation spectra obtained after Doppler cooling. The horizontal and vertical axes represent the laser sideband detuning and the parametric pump frequency, respectively. The left and right panels correspond to the RSB and BSB transitions, respectively. (b) Parametric pump frequency dependence of the resonance frequencies extracted from the spectra in (a). The points represent the resonance frequencies obtained from the experimental data, and the solid curves are fits to the data.}
    \label{figureS1}
\end{figure}

To determine the TMS coupling strength $\lambda_{\mathrm{TM}}$ used in the main text, we measured two-dimensional sideband spectra of mode $b$ by scanning the sideband detuning and the parametric pump frequency. Figure~\ref{figureS1}(a) shows the experimental results. As in the SMS case, both signal and idler transitions were observed in the RSB and BSB spectra. The resonance frequencies extracted from these measurements are plotted as points in Fig.~\ref{figureS1}(b). The blue and red points represent the resonance frequencies of the signal RSB and idler RSB transitions, respectively. The solid curves are fits to Eq.~(\ref{eq:freq of TMS bogoliubov}), yielding a coupling strength of $\lambda_{\mathrm{TM}}=2\pi\times(6.6\pm1.5)\,\mathrm{kHz}$.

\section{Motional Thermometry of Mode $a$}

\begin{figure}[t]
\includegraphics[keepaspectratio, width=0.6\textwidth]{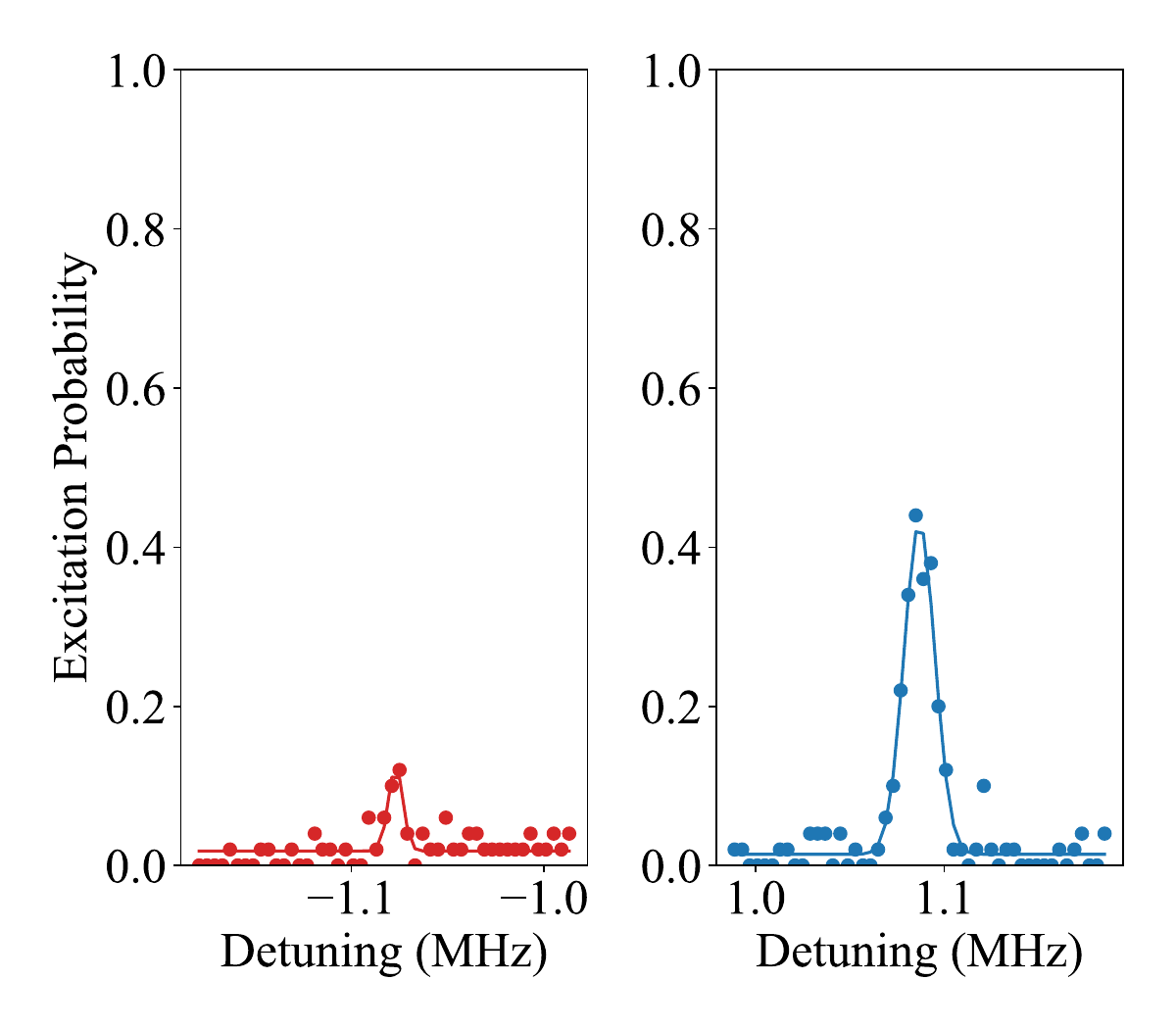}% Here is how to import EPS art
\caption{\label{figureS2}Sideband thermometry of the $x$-axis motional mode after sideband cooling. he left and right panels correspond to the RSB and BSB transitions, respectively. The points represent the experimental data, and the solid curves show the fits to the data.}
\end{figure}

To validate the mean phonon number of the $x$-axis motional mode estimated from the indirect thermometry presented in the main text, we performed sideband spectroscopy of the same mode without applying the parametric pump, under identical sideband cooling conditions. In this measurement, the laser frequency and intensity used for sideband cooling were kept unchanged, and conventional RSB and BSB excitation spectra were recorded. The experimental results are shown in Fig.~\ref{figureS2}. The points represent the experimental data, and the solid curves show the fits to the data. The mean phonon number of the $x$-axis motional mode obtained from the fits was $\bar{n}_a=0.34\pm0.07$, in agreement with the value estimated from the TMS-based indirect thermometry presented in the main text within the experimental uncertainties.

